\documentclass[conference]{IEEEtran}
\IEEEoverridecommandlockouts

\usepackage{cite}
\usepackage{amsmath,amssymb,amsfonts}
\usepackage{algorithmic}
\usepackage{graphicx}
\usepackage{textcomp}
\usepackage{xcolor}
\usepackage{url}
\usepackage{booktabs}

\def\BibTeX{{\rm B\kern-.05em{\sc i\kern-.025em b}\kern-.08em
    T\kern-.1667em\lower.7ex\hbox{E}\kern-.125emX}}

		\usepackage{fancyhdr}
 
 \fancypagestyle{arxivnotice}{%
 	\fancyhf{}

 	\fancyfoot[C]{%
 		\parbox{\textwidth}{%
 			\footnotesize
 			This work has been submitted to the IEEE for possible publication. Copyright may be transferred without notice, after which this version may no longer be accessible.
 		}%
 	}
 }

\begin{document}

\title{Student Perceptions of QMplus Usability in a Sino-British Transnational Education Programme}

\author{
	\IEEEauthorblockN{Dimitrios Chiotis}
	\IEEEauthorblockA{\textit{School of Physical and Chemical Sciences} \\
		\textit{Queen Mary University of London}\\
		London, United Kingdom \\
		d.chiotis@qmul.ac.uk}}

\maketitle

\thispagestyle{arxivnotice}


\begin{abstract}
Virtual learning environments (VLEs) form an important part
of transnational education, but students may experience
difficulties when platforms operate across languages and
institutional systems. This study examines how Queen Mary students in Hainan
within a Sino-British computational sciences and engineering
programme perceive the usability of QMplus
and what changes they believe would improve their experience.

A questionnaire collected 97 responses across four years
of study, with most respondents in Year 3. Questions explored
perceived usefulness, ease of use, English-language
difficulties, translation practices, navigation, access,
and communication. The analysis combined descriptive
statistics, four exploratory Spearman correlations, ranked
preferences for improvements, and descriptive coding of
open responses.

Most respondents considered the VLE useful for their learning
(82.5\%). However, 59 of 93 respondents reported missing at
least one deadline, announcement, or required activity because
they had not seen or understood the online information.
Translation of assessment instructions was common (80.4\%
at least sometimes), including among students comfortable
using an English-language learning environment. Greater
English-language difficulty was associated with more frequent
assessment translation ($\rho=0.491$), while platform-switching
overload was associated with more missed information
($\rho=0.277$). Both associations remained significant after
Holm adjustment across four correlations.

The findings suggest that perceived usefulness can coexist
with difficulties finding, interpreting, and keeping track
of information. Students' preferences and comments identify
bilingual guidance, clearer terminology, consistent module
organisation, consolidated calendars, and accessible support
as priorities for evaluation. The study contributes evidence
to inform adaptation of digital learning arrangements within
transnational partnerships. Its findings concern one programme,
rely on self-reported experiences, and predominantly reflect
Year 3 respondents.
\end{abstract}
\begin{IEEEkeywords}
transnational education, virtual learning environments, student experience, bilingual guidance, platform fragmentation
\end{IEEEkeywords}

\section{Introduction}
Virtual learning environments (VLEs) have become an important part of higher education, enabling student access to teaching materials, in-course assessments, feedback, and scheduling information \cite{coates2005lms}. These services continue to develop, with additional tools and integrations supporting teaching, learning, and communication.

Common VLE platforms include Moodle, Canvas, and Blackboard \cite{moodleFeatures,canvasNavigation,blackboardNavigation}. Although they offer similar functions, their organisation and navigation can differ across institutional implementations. 
Queen Mary University of London (QMUL) uses QMplus, a learning environment based on Moodle.

The delivery of transnational education (TNE) programmes introduces additional considerations for the use of VLEs. Students may be required to navigate an English-language platform while also accessing learning systems and resources in their native language. They therefore need to locate and interpret information across different interfaces, terminology, and languages.

These arrangements raise questions about students' everyday
use of institutional VLEs. Previous research has identified
academic language challenges among students studying through
English in TNE programmes in China \cite{cui2025language}.
Understanding assessment instructions, finding teaching
materials, and noticing important announcements require
students to manage both language and information across
institutional systems. An overall judgement of platform
usefulness may therefore provide only a partial account
of their experience.

In the science and engineering programme at Queen Mary School Hainan, QMplus provides access to technical teaching materials, assessment instructions, and feedback. Students need to locate and understand this information to prepare for teaching sessions and complete assessed work. Examining the platform’s usability can therefore help identify how digital learning arrangements support students’ participation in the transnational programme.

This study examines students' perceptions of QMplus usability through a questionnaire completed by 97 respondents across four years of study. It explores perceived usefulness, confidence using the platform, English language and Chinese translation practices, navigation, access, and communication. The aim is to identify practical improvements that could better support students' use of QMplus in a TNE setting.

The study addresses two research questions:

(RQ1) How do students perceive the usefulness and usability
of the VLE, and what language, access, and information-
coordination difficulties do they report?

(RQ2) What priorities for adaptation emerge from their
reported experiences and suggestions?
\section{Related Work}
Research on learning management systems has highlighted their
influence on university teaching, the organisation of learning,
and student engagement \cite{coates2005lms}. Students'
experiences depend on several aspects of implementation.
Al-Fraihat et al. identify system quality, information quality,
and support as factors associated with satisfaction and
perceived usefulness \cite{alfraihat2020success}. Naveh et al.
also report associations between course content, organisational
factors, and students' use of and satisfaction with learning
management systems \cite{naveh2010lms}. These findings support
examining specific experiences alongside overall satisfaction.

McGill and Klobas highlight the importance of task--technology
fit for the perceived impact of learning management systems,
while finding a weaker relationship with student grades
\cite{mcgill2009fit}. This distinction is relevant to the
present study, which examines students' reported ability
to access materials, interpret instructions, and keep track
of information rather than independently measured learning
outcomes.

Language introduces further considerations in TNE settings.
Cui and Gardiner identify academic language challenges among
students studying through English in TNE programmes in China
\cite{cui2025language}. Li and Shcheglova examine interactive
learning platforms in a Sino-British university, showing how
these tools can support participation while introducing
language-related processing demands \cite{li2026bridge}.
Although interactive classroom tools differ from institutional
VLEs, this research provides a reason to consider language
and translation alongside platform usability.

Moodle-based VLE use in UK TNE partnerships in China has
previously been examined through institutional feedback and
practice-based reports. Minutes from the 2017 E-Learning
Steering Group record participation from Nanchang students
in the QMplus Student Survey \cite{qmul2017qmplusSurvey}.
A connectivity case study documents difficulties accessing
QMplus at BUPT and Nanchang and describes technical measures
introduced to improve access \cite{jiscChinaConnectivity}.
Cavalli's presentation on the QMUL--NPU partnership also
discusses access difficulties, the use of complementary
platforms, and arrangements for organising online teaching
\cite{cavalliQmplusTne}. These sources establish that local
access and delivery arrangements have long been relevant
to Moodle-Based VLEs use in Sino-British TNE.

Other work has evaluated particular learning activities
and support resources. Inyang et al. describe a bilingual
materials-science glossary hosted on QMplus, with initial
student feedback reported in a conference abstract
\cite{inyang2025bilingualGlossary}. Alam et al. evaluate
self-revision quizzes in a TNE module over four academic
years, examining engagement, student feedback, and assessment
performance \cite{alam2025selfRevision}. These studies provide
relevant examples of targeted support and teaching
interventions, rather than evaluations of everyday platform
usability across a programme.

The present study builds on this work by examining perceived
usefulness, translation practices, information visibility,
and experiences of institutional systems together within
a  science and engineering TNE programme.
It distinguishes locating information when searching from
noticing it in time to act, using this distinction to
interpret responses rather than treating it as a directly
tested mechanism. Its contribution is to connect students'
reported experiences with their ranked preferences and open
suggestions, identifying practical priorities for adapting
VLE guidance and organisation to local needs. These priorities
are proposed for subsequent evaluation rather than presented
as demonstrated improvements to learning.

\section{Methodology}
\subsection{Setting and  Participants}
The study was conducted within a computational sciences
and engineering programme at Queen Mary School Hainan,
a transnational partnership between Queen Mary University
of London and Beijing University of Posts and Telecommunications
(BUPT). English is used for teaching delivered by QMUL. QMplus provides
teaching materials, assessment information, feedback, and
communications. The questionnaire also examined students'
experiences of switching between this VLE and BUPT's learning platforms.

The questionnaire received 97 responses: four from Year 1,
two from Year 2, 80 from Year 3, and 11 from Year 4.
Responses were collected between 25 August and 21 October
2026, with 77 submitted on 21 October. Recruitment took
place through email and invitations during lectures.
The sample was predominantly Year 3, and findings therefore
mainly reflect the experiences of that cohort. 

Year 3 students also provide a distinct demographic: students who have used QMplus for two years and are already experienced with it. 
The responses
were analyzed as a cross-sectional dataset rather than 
repeated measurements of the same students. Participation was voluntary.

\subsection{Instrument and Analysis}
The questionnaire contained 47 five-category rating items
covering perceived usefulness, confidence using QMplus,
English-language confidence, translation practices, navigation,
platform switching, support, and perceived learning benefits.
Agreement items used responses ranging from strongly disagree
to strongly agree, while frequency items used responses ranging
from never to always. Additional questions recorded year of
study, weekly access frequency, missed online information,
and ranked preferences for interventions. Three open questions
asked what students would change, what they liked most, and
what they considered the biggest problem.

The quantitative analysis used counts and percentages, with
the denominator stated for each result. Agreement was summarised
by combining agree and strongly agree. For frequency items,
responses of sometimes, very frequently, and always were
combined where results were described as occurring at least
sometimes. These were distinguished from responses indicating
very frequent or constant use.

For the missed-information question, four responses of
prefer not to say were excluded, leaving 93 substantive
responses. The item covered deadlines, announcements, and
required activities collectively. It was not
interpreted as a measure of missed assignment deadlines.
The rating item exported under the heading Column was excluded
because its wording could not be established.


Open responses were reviewed to identify recurring concerns
and suggested improvements.  Chinese-language comments were translated with AI assistance
without independent bilingual verification, which may have
affected their interpretation.

Non-substantive entries, such as punctuation
or isolated numbers, were distinguished from explicit reports
of no problems. Comments could contribute to more than one
theme where appropriate.

Students were presented with seven proposed improvements
and asked to order the statements by preference. The analysis
summarised first-place rankings and inclusion within the
first three positions. Each respondent contributed one
first-place ranking and three first-three placements.

Four exploratory relationships were examined using Spearman's
rank correlation. Five-category responses retained their
original ordering. Missed information was coded as none,
once, twice, or three or more occurrences; four respondents
selecting ``prefer not to say'' were excluded from that
comparison. Two-sided permutation tests used 99,999
permutations, with Holm adjustment across the four tests.
\section{Results}
Unless otherwise stated, percentages use all 97 respondents.
For each item, $n$ denotes the number selecting the response
category or categories reported.
\subsection{Perceived Usefulness and Usability}
\begin{figure}[t]
\centering
\includegraphics[width=1\columnwidth]{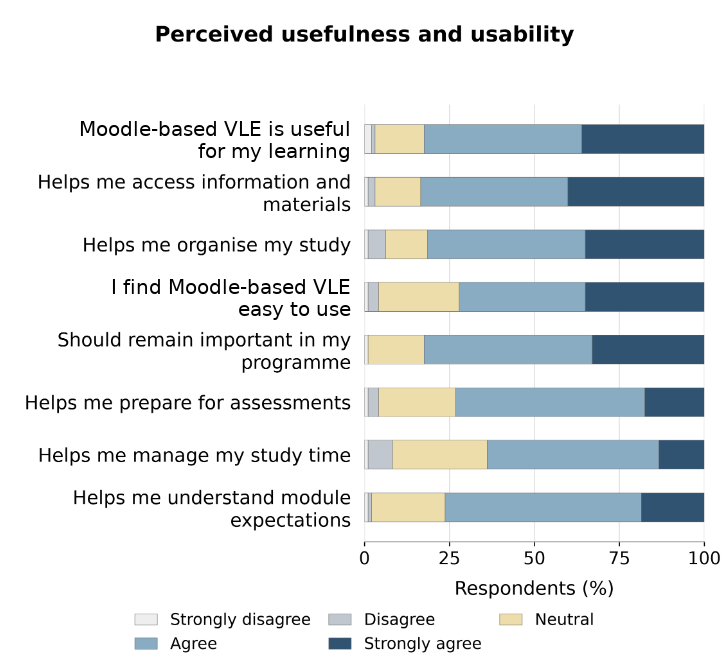}
\caption{Perceived usefulness and usability ($N=97$).
Full agreement distributions are shown. Item labels are abbreviated.}
\label{fig:usability}
\end{figure}

Most respondents considered QMplus useful for supporting their learning
(82.5\%, $n=80$), while 83.5\% ($n=81$) agreed that it helped them
access information and learning materials. Overall ease of use received
agreement from 72.2\% ($n=70$), and 87.6\% ($n=85$) agreed that they
could locate assignment instructions, deadlines, and feedback
as shown in Figure~\ref{fig:coordination}. Figure~\ref{fig:usability}
shows eight items on perceived usefulness and usability. Each received
97 responses. Agreement that QMplus helped students organise their study
was reported by 81.4\% ($n=79$), prepare for assessments by 73.2\%
($n=71$), and manage study time by 63.9\% ($n=62$).

Connectivity affected effective use according to 67.0\% ($n=65$).
Bilingual guidance would help with important tasks according to
62.9\% ($n=61$), while 56.7\% ($n=55$) agreed that they knew where
to obtain help when experiencing a problem.

\subsection{Language and Translation Practices}
\begin{figure}[t]
\centering
\includegraphics[width=\columnwidth]{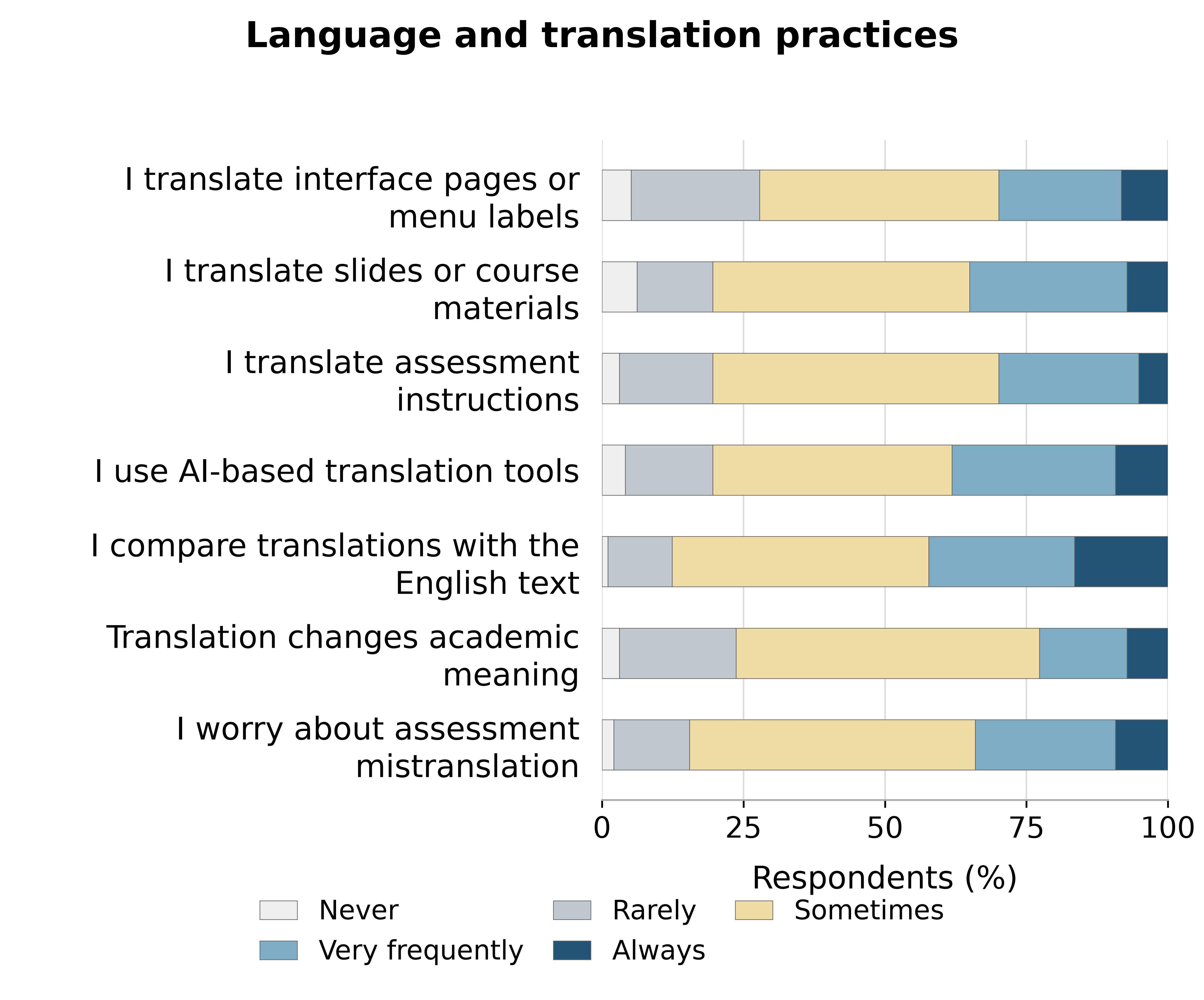}
\caption{Language and translation practices ($N=97$). Items cover
translation use, checking, and perceived risks; they do not form a
single directional scale. Item labels are abbreviated.}
\label{fig:translation}
\end{figure}

Translation of assessment instructions occurred at least sometimes for
80.4\% ($n=78$), with the same proportion translating course materials
at least sometimes. The proportions translating very frequently or always
were 29.9\% ($n=29$) for assessment instructions and 35.1\% ($n=34$)
for course materials. Fig.~\ref{fig:translation} shows these distributions
alongside translation practices and concerns.

Among the 76 respondents comfortable using an English-language learning
environment, 58 (76.3\%) translated assessment instructions at least
sometimes. Concern that translation might cause misunderstanding of
assessment requirements was reported at least sometimes by 84.5\%
($n=82$). In addition, 76.3\% ($n=74$) reported that machine translation
changed the academic meaning of course information at least sometimes.
These are perceived rather than independently verified translation effects.

\subsection{Information Visibility and Platform Coordination}
\begin{figure}[t]
\centering
\includegraphics[width=1\columnwidth]{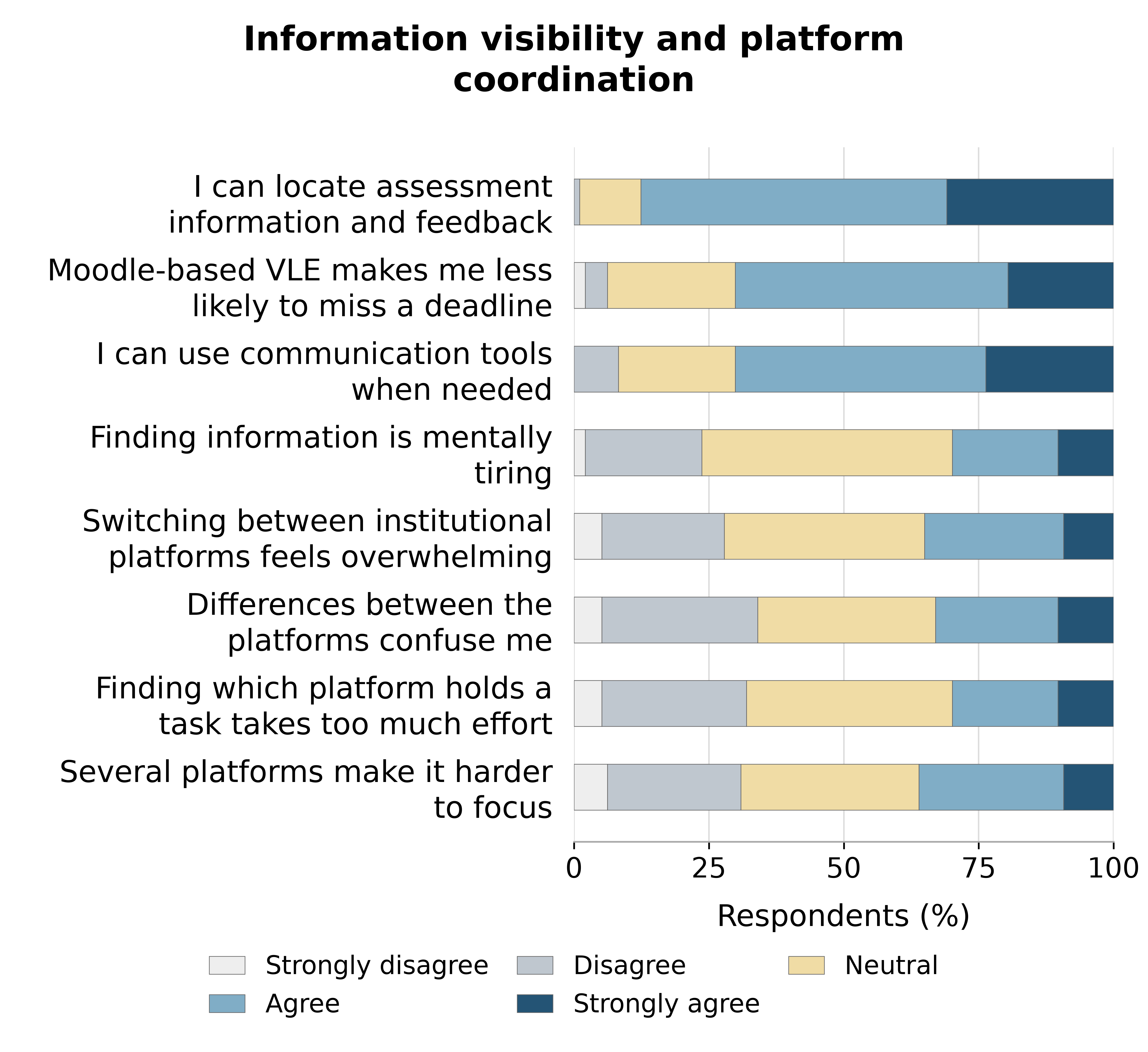}
\caption{Information visibility and platform coordination ($N=97$).
Statements include both reported capabilities and difficulties;
agreement does not have the same interpretation across all items.
Item labels are abbreviated.}
\label{fig:coordination}
\end{figure}

Fig.~\ref{fig:coordination} shows eight statements on information
visibility and platform coordination. Respondents agreed that finding
information was mentally tiring (29.9\%, $n=29$), that differences
between QMplus and BUPT learning platforms were confusing (33.0\%, $n=32$),
and that using several platforms made it harder to focus (36.1\%, $n=35$).

Four respondents selected prefer not to say for the missed-information
question. Of the remaining 93, 59 (63.4\%) reported missing at least one
deadline, announcement, or required activity because they had not seen or
understood the online information. Specifically, 23 reported one event,
26 reported two, and 10 reported three or more; 34 reported none.
The item combines different events and does not measure missed assignment
deadlines alone. Among students who considered QMplus useful, 49 also
reported at least one missed-information event.

Across all 97 respondents, 34 (35.1\%) agreed that switching between QMplus
and BUPT learning platforms felt overwhelming.

\subsection{Priorities for Improvement}
\begin{figure}[t]
\centering
\includegraphics[width=1\linewidth]{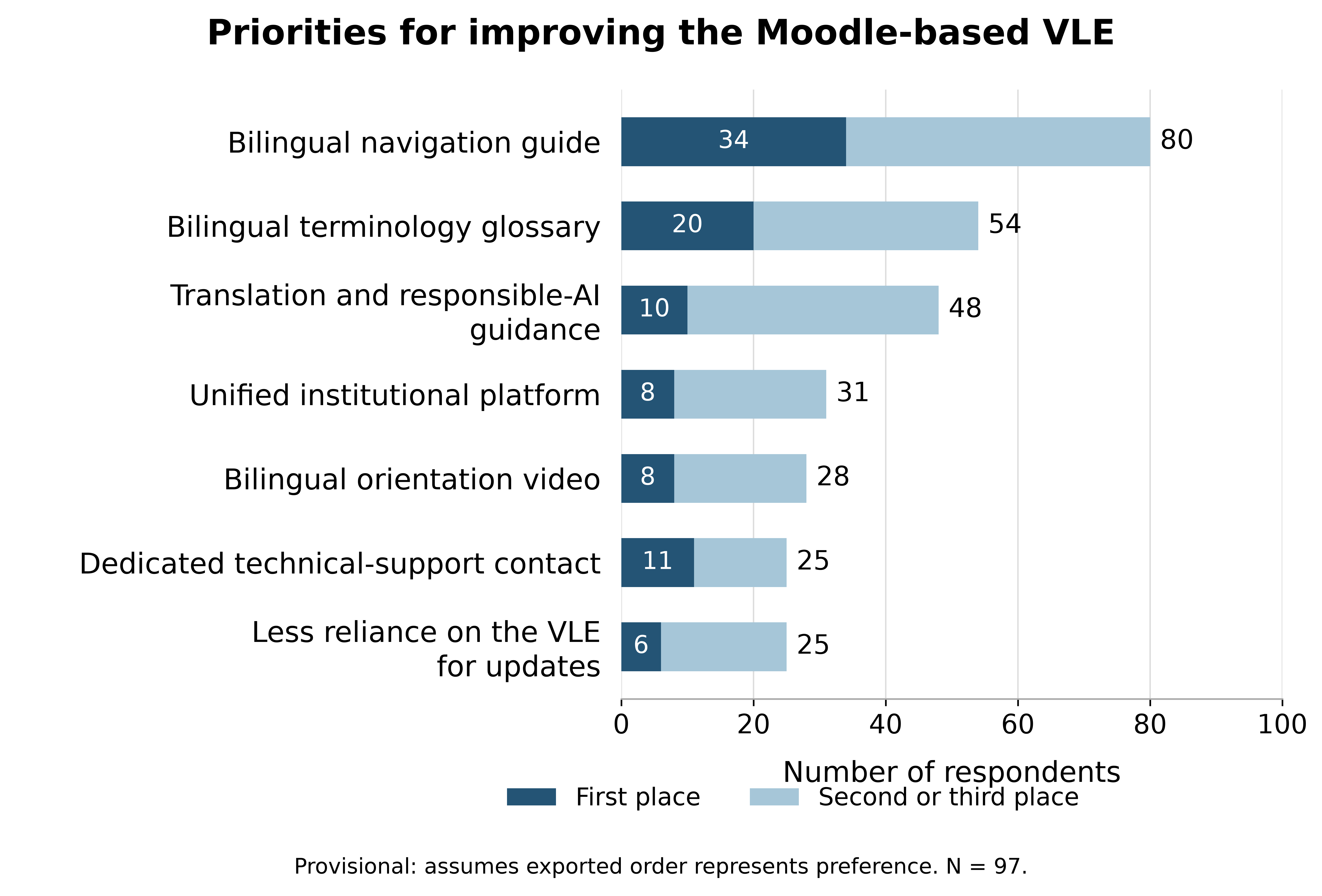}
\caption{Priorities for improving QMplus ($N=97$).
Full bars show first-three placements; dark segments show
first-place responses. Numbers at bar ends include first place.
Labels are abbreviated.}
\label{fig:ranked_priorities}
\end{figure}

Bilingual navigation guidance was the clearest priority,
appearing in the first three positions for 80 respondents
(82.5\%) and in first place for 34 (35.1\%). A bilingual
glossary appeared in the first three positions for 54
respondents (55.7\%), followed by translation and responsible-AI
guidance for 48 (49.5\%; Figure~\ref{fig:ranked_priorities}).

These preferences suggest that helping students navigate and
interpret the existing platform may be a useful starting point
for adaptation. They are consistent with the reported
translation practices and support a focus on task-based
bilingual guidance and explanations of common platform terms.
The translation and responsible-AI option combines two forms
of guidance, so its ranking cannot establish which component
students valued most.

A unified host-partner platform appeared in the first three
positions for 31 respondents (32.0\%). This indicates interest
in coordination, although it received fewer first-three
placements than the three language-related options. Lower
placement does not establish that an intervention is
unnecessary, particularly when students must prioritise
among alternatives.

The rankings therefore identify student-supported priorities
for evaluation rather than demonstrating which changes would
improve learning. 
\subsection{Open Responses}
An initial descriptive review of the three open
questions identified 40 code-able suggestions for improvement,
60 comments on positive features, and 48 comments on problems.
Overall, 68 respondents contributed at least one code-able
comment. Responses could receive more than one code, while
placeholders and unclear entries were recorded separately.

Table~\ref{tab:open_themes} summarises the leading themes
in suggested changes and reported problems.

Centralised access to learning resources was the most
frequently coded positive feature (21 comments), followed
by ease of use and visual design (14). One respondent valued
that ``All learning materials and submission portals are
gathered in one place.'' However, speed, connectivity, and
login difficulties appeared in 20 problem responses,
language and translation in 12, and navigation and
organisation in seven.

Suggested improvements focused on deadlines, reminders, and
information visibility (12 comments), language support
(eight), and navigation and organisation (seven). Examples
included ``A calendar that summarizes all subject deadlines''
and ``Provide bilingual Chinese-English guidance and glossary
for platform functions.'' Notification preferences differed:
some respondents requested email reminders, while another
preferred a central information bar with less reliance on
email. These comments complement the rating and ranking results by
illustrating practical difficulties and possible adaptations.

\begin{table}[t]\label{tab:open_themes}
\caption{Leading themes in suggested changes and reported problems}
\label{tab:open_themes}
\centering
\footnotesize
\setlength{\tabcolsep}{4pt}
\renewcommand{\arraystretch}{1.15}
\begin{tabular}{@{}p{0.46\columnwidth}rr@{}}
\toprule
Theme &
\shortstack{Suggested changes\\($N=40$)} &
\shortstack{Reported problems\\($N=48$)} \\
\midrule
Deadlines, reminders and information visibility
    & 12 (30.0\%) & 5 (10.4\%) \\
Speed, connectivity and login
    & 6 (15.0\%) & 20 (41.7\%) \\
Language and translation
    & 8 (20.0\%) & 12 (25.0\%) \\
Navigation and organisation
    & 7 (17.5\%) & 7 (14.6\%) \\
\bottomrule
\end{tabular}

\smallskip
\begin{minipage}{\columnwidth}
\scriptsize
Values are $n$ (\% of coded comments for each question).
The table includes themes among the three most frequently
mentioned in either question. Codes may overlap. Chinese translations lack independent bilingual verification.
\end{minipage}
\end{table}

\subsection{Exploratory Associations}

\begin{figure}[t]
    \centering
\includegraphics[width=1\columnwidth]{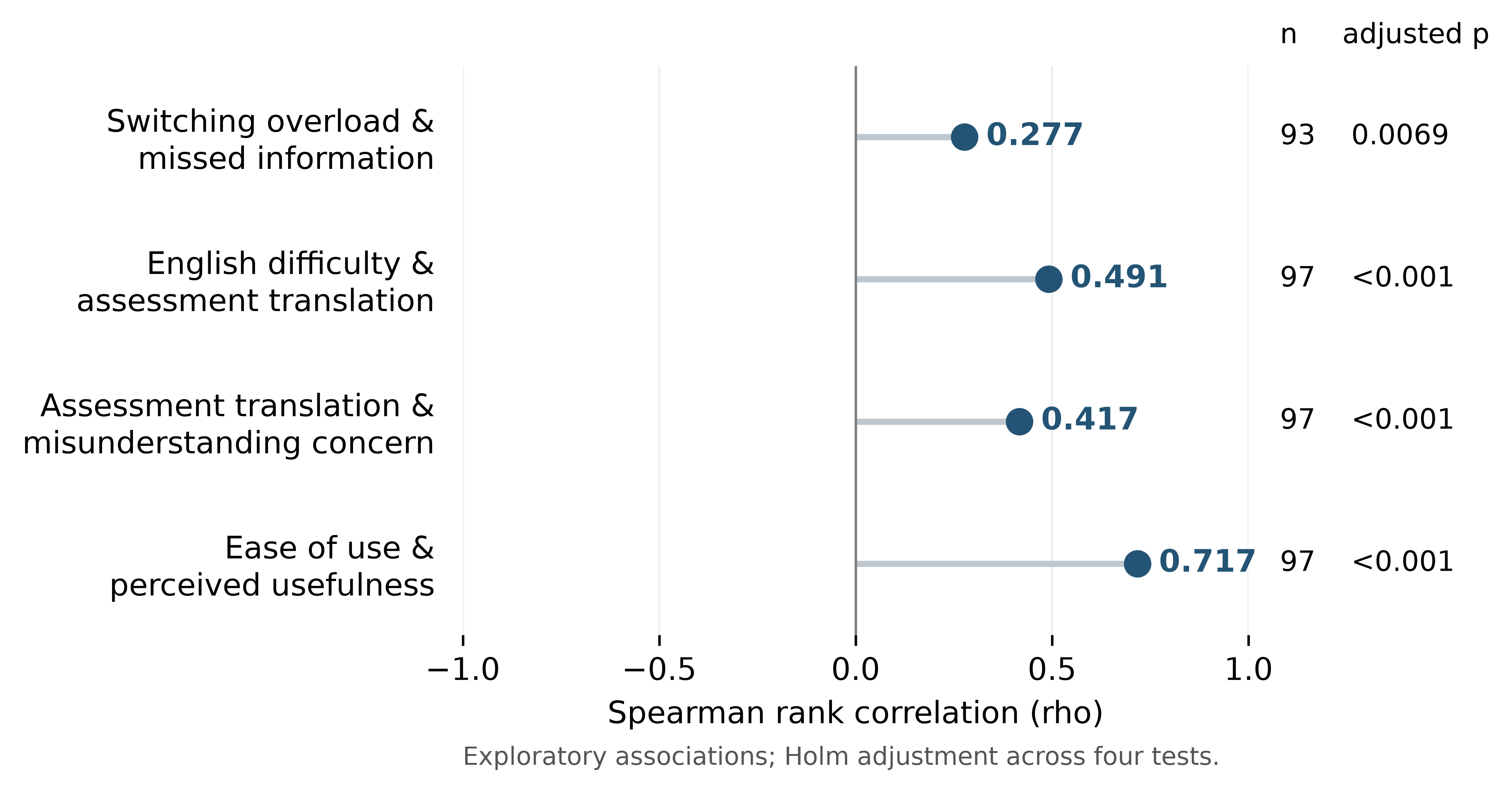}
    \caption{Exploratory Spearman correlations between reported
    experiences. Two-sided permutation tests used 99,999
    permutations, with Holm adjustment across four comparisons.
    Lines connect estimates to zero.}
    \label{fig:correlations}
\end{figure}

Fig.~\ref{fig:correlations} presents the four coefficients,
valid sample sizes, and Holm-adjusted $p$-values. Greater difficulty understanding English was associated with
more frequent translation of assessment instructions
($\rho=0.491$). Translation frequency was also positively
associated with concern about misunderstanding assessment
requirements ($\rho=0.417$). Students reporting greater
overload when switching between platforms tended to report
more missed information ($\rho=0.277$). Ease of use and
perceived usefulness showed the strongest association
($\rho=0.717$).

 The correlation analyses were exploratory. Holm adjustment
was applied across the four reported correlations, but does
not account for all analyses considered during exploration.
The associations are based on self-reported responses and
do not establish causal relationships.
\section{Discussion and Limitations}
\subsection{Student-Informed Design Implications}
The findings suggest that students value QMplus while still
experiencing difficulties finding, interpreting, and keeping
track of information. Positive perceptions of usefulness
therefore provide only part of the picture. The open responses
illustrate this distinction: students appreciated centralised
resources but also described problems with access speed,
language, and navigation.

These findings are consistent with research emphasising
system quality, information quality, and support alongside
perceived usefulness
\cite{alfraihat2020success,naveh2010lms}. They also complement
the task--technology perspective \cite{mcgill2009fit} by
identifying difficulties associated with interpreting
instructions and coordinating information across institutional
systems. The present study combines these experiences
within one TNE programme, without establishing that they
are unique to transnational settings.

Bilingual task guidance is one priority for adaptation.
Translation was common even among students comfortable using
an English-language learning environment, while bilingual
navigation guidance and a glossary received strong support
in the rankings. Short guides explaining common
tasks, platform terms, and assessment processes could provide
targeted support. Original English instructions should remain
available alongside any translated explanations, with important
assessment terminology checked for accuracy.

Information visibility is another priority. Students'
suggestions for calendars and reminders complement the
reported missed-information events. Consistent module layouts,
a consolidated deadline view, and configurable notifications
could help students keep track of requirements. Clear guidance
on the responsibilities of each institutional platform may
also help address the difficulties associated with switching
systems. However, the exploratory association between
switching overload and missed information does not establish
that switching caused these events or that a complete
platform merger is necessary.

Access and support also require attention. Reports of slow
loading, unstable connections, and login difficulties suggest
a need to test performance from students' actual locations
and connections. Visible help routes and clear confirmation
of submission status could address additional concerns.
These adaptations are priorities informed by students'
responses; their effectiveness has not been demonstrated
by this study.

These exploratory associations describe patterns within
students' self-reports and do not establish causal
relationships. Translation may serve as a checking strategy
as well as a response to language difficulty. The strong
association between ease of use and usefulness may also
reflect a shared overall evaluation of the platform.

\subsection{Limitations}
The study concerns one programme and is based on a
self-selected sample with an unknown response rate.
Year 3 students accounted for 80 of the 97 responses,
limiting comparisons between years and generalisation
to other cohorts or TNE settings.

The cross-sectional, self-reported data cannot establish
causation or effects on attainment. Missed-information
events were not checked against activity logs or assessment
records. The relevant question also combined deadlines,
announcements, and required activities, so its responses
cannot be interpreted as missed assignment deadlines alone.
Without a comparison group, the study cannot establish
whether these difficulties are more common in TNE than
in other educational settings.

Questionnaire design introduces further limitations.
Agreement and frequency response formats were used, and
64 respondents reported using translation to understand
the survey at least sometimes. Differences in interpretation
may therefore have affected responses. 

Some open responses were placeholders or lacked sufficient
detail, while some rating blocks contained uniform responses.
Neither pattern alone establishes inattentive participation.
Descriptive coding involved interpretation of brief comments.
AI-assisted translations of Chinese-language responses lacked
independent bilingual verification, which may have affected
their interpretation. Theme counts describe the comments
provided rather than the prevalence of difficulties across
the cohort.

\section{Conclusion}
Students generally perceived QMplus as useful,
while reporting translation needs and difficulties with
access, navigation, and information coordination. Exploratory
correlations linked English-language difficulty with assessment
translation and platform-switching overload with missed
information.

Students' preferences and comments identified bilingual
guidance, clearer terminology, consistent module organisation,
consolidated calendars, and visible support as priorities for
adaptation. The study contributes a contextualised account
of VLE use within a computational sciences and engineering
TNE programme. Future work should evaluate targeted changes
using task completion, navigation time, and comprehension
alongside students' perceptions.

\bibliography{references}
\end{document}